\documentclass[conference,9pt]{IEEEtran}
\IEEEoverridecommandlockouts
\usepackage{cite}
\usepackage{amsmath,amssymb,amsfonts}
\usepackage{graphicx}
\usepackage{textcomp}
\usepackage{xcolor}
\usepackage{tikz}
\usepackage{kotex}
\usepackage{xspace}
\usepackage{algorithm}
\usepackage{algpseudocode}
\usepackage[caption=false,font=footnotesize]{subfig}
\usepackage{booktabs}
\usepackage{makecell}
\usepackage{colortbl}
\usepackage{enumitem}
\usepackage{url}
\usepackage{listings}
\lstdefinestyle{kernel}{language=Python, basicstyle=\ttfamily\scriptsize,
  numbers=left, numberstyle=\tiny, numbersep=6pt, xleftmargin=1.8em,
  frame=lines, columns=fullflexible, keepspaces=true, showstringspaces=false}

\newcommand{\sys}[1]{\textsc{#1}\xspace}

\newcommand{\perry}{\sys{Perry}}

\definecolor{xkPurple}{HTML}{AA00AA}
\definecolor{xkGreen}{HTML}{009900}
\definecolor{xkTeal}{HTML}{008CAA}
\definecolor{xkHighlight}{HTML}{FFEBD9}

\usepackage{lstlinebgrd}

\lstdefinestyle{xkernel}{
    language=Python,
    basicstyle=\fontfamily{pcr}\selectfont\footnotesize,
    keywordstyle=\color{xkPurple},
    commentstyle=\color{xkGreen},
    stringstyle=\color{xkTeal},
    morekeywords=[2]{jit,load,store},
    keywordstyle=[2]\color{xkGreen},
    morekeywords=[3]{cdiv,arange},
    keywordstyle=[3]\color{xkTeal},
    frame=none,
    numbers=none,
    backgroundcolor=\color{white},
    showstringspaces=false,
    keepspaces=true,
    columns=fullflexible,
    tabsize=4,
    breaklines=false,
    aboveskip=5pt,
    belowskip=0pt,
    linebackgroundcolor={%
        \ifnum\value{lstnumber}>5\relax
            \ifnum\value{lstnumber}<8\relax
                \color{xkHighlight}%
            \fi
        \fi
    },
    linebackgroundsep=2pt,
    linebackgroundwidth=\linewidth
}

\def\BibTeX{{\rm B\kern-.05em{\sc i\kern-.025em b}\kern-.08em
    T\kern-.1667em\lower.7ex\hbox{E}\kern-.125emX}}

\newcommand{\ablpanel}[1]{%
  \ratepull{\hspace*{-10pt}\includegraphics[width=0.3103\linewidth]{#1}\hspace*{10pt}}}
\newcommand{\parampanel}[1]{%
  \ratepull{\includegraphics[width=0.3238\linewidth]{#1}}}
\newcommand{\abllegend}{\makebox[0pt][l]{\raisebox{67.5pt}[0pt][0pt]{\makebox[\linewidth]{\includegraphics[width=139.4pt]{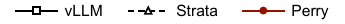}}}}}

\begin{document}

\title{Reducing KV Cache Restoration Stalls in LLM Serving}

\newcommand*\circled[1]{%
  \tikz[baseline=(char.base)]{
    \ifnum#1>9
      \node[shape=circle,draw,inner sep=0.1pt] (char) {\footnotesize #1};
    \else
      \node[shape=circle,draw,inner sep=0.1pt] (char) {#1};
    \fi
  }
}

\author{\IEEEauthorblockN{Hyunmok Choi\textsuperscript{*}, Younghun Go\textsuperscript{*}, Jaerim Park, Minchul Kang, Chuck Yoo\textsuperscript{\dag}, and Gyeongsik Yang\textsuperscript{\dag}}
\IEEEauthorblockA{\textit{Department of Computer Science and Engineering, Korea University}\\
Seoul, Republic of Korea}
\thanks{\fontsize{6}{7}\selectfont \textsuperscript{*}Equal contribution.\quad \textsuperscript{\dag}Corresponding authors.}}

\maketitle

\begin{abstract}
Overlapping KV cache restoration with inference is a common approach to hiding the latency of fetching KV caches from CPU memory in LLM serving. However, we find that existing approaches suffer from substantial inference stalls, with mean time to first token (TTFT) reaching up to 24$\times$ that of ideal restoration. Our analysis reveals that these stalls stem from three sources: excessive copy submission overhead on the CPU, head-of-line blocking on the DMA engine, and resource contention on streaming multiprocessors (SMs). To address these bottlenecks, we propose \perry, a KV cache restoration engine that coordinates data movement across the CPU, DMA engine, and SMs. \perry isolates latency-critical model input transfers from bulk KV cache transfers and aggregates fine-grained copies into large DMA transfers followed by lightweight GPU-local scattering. Experimental results show that \perry reduces mean TTFT by 15\%--96\% and mean end-to-end latency by 5\%--92\% over state-of-the-art approaches, while achieving 95\% of the available PCIe bandwidth.
\end{abstract}


\section{Introduction}\label{sec:intro}
Key-value (KV) caching is essential for efficient large language model (LLM) serving~\cite{vLLM}. It reuses previously computed attention states to avoid redundant computation. However, the KV cache grows with context length, making it difficult to keep the caches of many long-context requests in GPU memory. Modern serving systems therefore retain KV caches in larger CPU memory and copy them back to GPU memory when needed~\cite{CachedAttention, Mooncake, LMCache, vllm-offloading, Strata}. We refer to this operation as KV restoration. Efficient KV restoration is thus critical to translating cache reuse into low serving latency.

State-of-the-art (SOTA) serving systems use two approaches to reduce this latency. First, vLLM utilizes the GPU's direct memory access (DMA) engine, a dedicated hardware unit that transfers data independently of the GPU's streaming multiprocessors (SMs)~\cite{nvidia-dual-copy-engines, nvidia-overlap-transfers}. Offloading the copy to the DMA engine leaves the SMs available for inference. Second, Strata executes a GPU copy operation (kernel) on a small subset of the SMs while leaving the remaining SMs available for inference. Both approaches aim to hide restoration latency by overlapping KV restoration with inference. 

Despite these efforts, we find that KV restoration remains a major stall point of serving latency even in SOTA systems. On long-context requests, vLLM and Strata exhibit time to first token (TTFT) of 24$\times$ and 7.5$\times$ that of an ideal case with zero restoration time, and end-to-end (E2E) latency of 11$\times$ and 4.3$\times$, respectively (details in \S\ref{sec:motivation}).

To our knowledge, this work is the first to show that SOTA KV restoration, intended to overlap with inference, in fact delays it, and to identify the root causes as follows. First, vLLM's DMA-based restoration delays inference even while the SMs remain available. Because the KV cache is scattered across non-contiguous regions of GPU memory, restoration requires many small copies through the DMA engine. Submitting them blocks the CPU-side serving engine from scheduling subsequent inference steps, causing \emph{CPU-side delay}. Even steps already scheduled are delayed: before each step, the serving engine copies CPU-prepared model inputs to GPU memory, and these small input copies share the DMA engine with gigabytes of KV restoration and must wait behind it, causing \emph{DMA-side delay}. Inference therefore cannot begin even when the SMs are idle, stalling requests whose KV is already in GPU memory.

Second, Strata avoids the delays by performing restoration by copy kernels on SMs. However, these kernels compete with inference for SM resources, causing \emph{SM-side delay}. Restricting the copy kernel to a small subset of the SMs reduces its use of SM resources but does not fully isolate it from inference. Even when the kernels run on different SMs, they still share the L2 cache and GPU memory bandwidth~\cite{Orion}, so restoration traffic can interfere with inference memory accesses. Our measurements show that inference slows by $\sim$36\% when running concurrently with the copy kernel, while restoration achieves lower transfer throughput than the DMA-based approach. Together, these findings reveal a fundamental limitation of existing systems: they commit the restoration to either the DMA engine or the SMs, which delays scheduling, input copies, or inference to proceed.

To overcome the limitation, we propose \perry, a new KV restoration engine that rearchitects how restoration uses all three resources on its path: CPU, DMA engine, and SMs. The key insight is that the DMA engine is efficient only for a few large copy operations, whereas the SMs can quickly perform small input copies and move data within GPU memory. Unlike a copy kernel that runs throughout the CPU-to-GPU transfer, such SM work is short-lived and does not noticeably delay inference. Based on this insight, \perry introduces two mechanisms. First, a lightweight \emph{DMA-bypass kernel} performs input copies on the SMs, allowing inference to begin without waiting for KV restoration on the DMA engine. Second, \emph{stage-then-scatter} stages the KV cache in a contiguous GPU buffer through a few large copy operations on the DMA engine and then uses the SMs to scatter it to its non-contiguous destinations, relieving the CPU-side serving engine of submitting many small copy operations.

We implement \perry in vLLM and evaluate it with Qwen2.5 (7B) and Phi-3 (14B) on NVIDIA H100 GPUs using a long-context workload across request rates. The major contributions of this paper are as follows:
\begin{itemize}[leftmargin=*]
\item Demonstrate, for the first to our knowledge, that SOTA KV restoration remains a major source of serving latency and uncover the root causes.
    \item Design \perry, a KV restoration engine that addresses these root causes by rearchitecting how restoration uses the CPU, the DMA engine, and the SMs through DMA-bypass kernel and stage-then-scatter.
    \item Reduce mean TTFT by 18\%--96\% over vLLM and 15\%--95\% over Strata, and mean E2E latency by 14\%--92\% and 5\%--91\%, respectively. \perry's mean E2E latency remains within 1.4$\times$ of the ideal case, while \perry utilizes nearly all available memory bandwidth (95\%).
\end{itemize}

\section{Background}\label{sec:background}
\begin{figure}[t]
\centering
\includegraphics[width=0.8\linewidth]{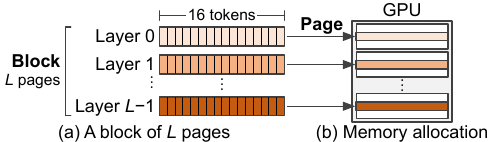}\vspace{-.5em}
\caption{KV cache layout in LLM serving systems.}\label{fig:1}\vspace{-1em}
\end{figure}

\noindent\textbf{KV cache management.}
Fig.~\ref{fig:1} shows how SOTA LLM serving systems, such as vLLM, manage the KV cache. A serving system allocates and reuses the KV cache in units of \emph{blocks}. A block holds the KV cache of a fixed number of consecutive tokens (e.g., 16) for all $L$ layers of the model (Fig.~\ref{fig:1}a). Within a block, the KV cache of each layer occupies one contiguous chunk of memory, which we call a \emph{page}. So, a block consists of $L$ pages. The page size is determined by the model (i.e., the size of key and value tensors per token) and the number of tokens per block. For example, in Qwen2.5 (7B), $L$ is 28 and a page is 32 KB, so a block takes 896 KB.
{Fig. \ref{fig:1}b shows where the $L$ pages of a block are placed in GPU memory. The serving system allocates these pages, one per layer, at arbitrary, non-contiguous locations. vLLM tracks the GPU memory location of each page using its internal data structures such as block table.}

\begin{figure}[t]
\centering
\includegraphics[width=.9\linewidth]{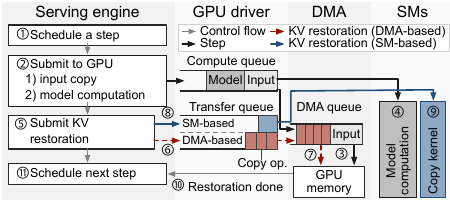}\vspace{-.5em}
\caption{Serving execution and KV restoration.}\label{fig:2}\vspace{-1.5em}
\end{figure}

\noindent\textbf{Serving and KV restoration.}
{Fig.~\ref{fig:2} shows the serving and KV restoration workflow. The serving system receives inference requests from users. We refer to requests whose KV cache is already in GPU memory as ready requests, and those whose KV cache must be restored from CPU memory as waiting requests. The system processes requests in units of \emph{steps}~\cite{Orca}. In each step, it runs a batch of ready requests while copying the KV cache of waiting requests to GPU memory. This copying process is called \emph{KV restoration}.}

{Specifically, the serving engine selects ready requests to form a batch ($\circled{1}$ in Fig.~\ref{fig:2}). It then submits 1) an \emph{input copy request} and 2) a \emph{model computation request} to the GPU ($\circled{2}$). The input copy request instructs the GPU to transfer the \emph{model inputs} from CPU memory to GPU memory. These inputs are typically less than tens of KBs in size and include metadata needed to run the batch, such as the indices of the scheduled requests and their KV-cache locations in GPU memory. The model computation request instructs the GPU to execute the model's forward-pass kernels. The GPU driver places both requests in its \emph{compute queue}. The DMA engine first performs the input copy ($\circled{3}$), and the SMs execute model computation ($\circled{4}$) only after the copy completes~\cite{cuda-guide, nvidia-overlap-transfers}.}

{After submitting these two, the engine initiates KV restoration for waiting requests {whose KV cache fits in GPU memory} ($\circled{5}$), allowing restoration to overlap with model computation. The DMA-based and SM-based approaches differ in which hardware unit performs the restoration. In the DMA-based approach (vLLM, $\circled{6}$), the engine submits a separate copy request for each page because the pages of a block are non-contiguous in GPU memory. The number of copy requests therefore equals the number of blocks to restore multiplied by the number of layers. The driver places these requests in a separate \emph{transfer queue}~\cite{cuda-guide, yan2026driver}, so the copies need not wait for model computation to complete. The DMA engine then performs the page copies one by one ($\circled{7}$). Both the input copy and KV restoration transfer data from CPU memory to GPU memory and use the same DMA engine. In the SM-based approach (Strata, $\circled{8}$), the engine instead submits a request to launch a copy kernel, which the SMs execute alongside model computation ($\circled{9}$). Restoration by SM thus shares the SMs with model computation. In both approaches, once restoration completes, the engine is notified ($\circled{10}$), and the waiting requests become ready to join the batch of a later step.}

{After submitting the KV restoration requests, the engine schedules the next step ($\circled{11}$) without waiting for the current batch's model computation to complete, a mechanism called \emph{asynchronous scheduling}~\cite{vllm-async-sched, sglang-v04}.}

{Both restoration approaches thus aim to overlap KV restoration with model computation without delaying step execution. However, in the next section, we show that restoration significantly delays step execution in both approaches.}

\section{Motivating Experiments}\label{sec:motivation}
\subsection{Setup}\label{sec:mot-setup}
We conduct motivating experiments on a GPU server equipped with an NVIDIA H100 80GB GPU connected via PCIe Gen5 x16. As the workload, we run Qwen2.5 (7B) \cite{qwen25} on LooGLE~\cite{LooGLE}, a representative and widely used long-context dataset \cite{Mooncake, Strata}, and randomly sample 6K requests. We also enable KV offloading to 160\,GB of CPU memory. The maximum model length is set to 256K tokens and the chunked prefill size to 8,192 tokens.

We compare the following three techniques:

\begin{itemize}[leftmargin=*,itemsep=0pt,topsep=0pt]
    \item \textbf{vLLM} \cite{vllm-offloading}: DMA-based KV restoration.
    \item \textbf{Strata}~\cite{Strata, sglang-hicache}: SM-based KV restoration that uses several SMs to transfer the KV cache (2 of the 132 SMs~\cite{nvidia-hopper} by default).
        \item \textbf{Ideal}: An ideal scenario with the same serving configuration in vLLM but zero KV restoration delay ($\circled{6}$--$\circled{10}$ in Fig.~\ref{fig:2}). Restoration therefore does not degrade serving performance, providing an ideal reference for comparison with SOTAs.
\end{itemize}

We report three key serving metrics \cite{DistServe, Jenga}:
\begin{itemize}[leftmargin=*,itemsep=0pt,topsep=0pt]
    \item \textbf{TTFT}: time from request arrival to the first output token.
    \item \textbf{Time per output token (TPOT)}: average time to generate each subsequent token.
    \item \textbf{E2E latency}: time from request arrival to the last output token, which equals TTFT plus TPOT multiplied by the number of remaining output tokens.
\end{itemize}
For each metric, we report the mean and 99th percentile (P99) across requests, normalizing each value to that of ideal.

\begin{figure}[t]
\vspace{1em}
\centering
\includegraphics[width=0.7\linewidth]{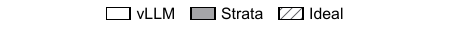}\\[-12pt]
\hspace*{20pt}%
\subfloat[TTFT\label{fig:mot-ttft}]{\hspace*{-20pt}\includegraphics[width=0.31\linewidth]{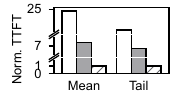}}\hfill
\subfloat[TPOT\label{fig:mot-tpot}]{\hspace*{-20pt}\includegraphics[width=0.31\linewidth]{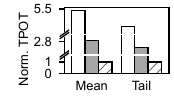}}\hfill
\subfloat[E2E latency\label{fig:mot-e2e}]{\hspace*{-20pt}\includegraphics[width=0.31\linewidth]{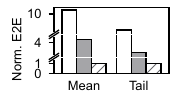}}
\caption{Motivating experiment results.}
\label{fig:mot}
\end{figure}

\subsection{Results}
\noindent\textbf{TTFT.} 
Fig.~\ref{fig:mot-ttft} shows the mean and P99 TTFT normalized to the ideal case. Compared with the ideal case, vLLM and Strata exhibit 24$\times$ and 7.5$\times$ higher TTFT on average, and 12.9$\times$ and 6.7$\times$ at P99, respectively. Although Strata reduces TTFT compared with vLLM, its TTFT remains substantially higher than in the ideal case.

\noindent\textbf{TPOT.} 
Fig.~\ref{fig:mot-tpot} shows the normalized TPOT. Compared with the ideal case, vLLM and Strata exhibit 5.4$\times$ and 2.8$\times$ higher TPOT on average, and 4.3$\times$ and 2.6$\times$ at P99, respectively.

\noindent\textbf{E2E latency.} 
Fig.~\ref{fig:mot-e2e} shows the normalized E2E latency. Compared with the ideal case, vLLM and Strata exhibit 11$\times$ and 4.3$\times$ higher E2E latency on average, and 6.2$\times$ and 3.1$\times$ at P99, respectively.

The results show that both restoration approaches remain far from the ideal case despite overlapping KV restoration with inference. We refer to the additional serving latency caused by KV restoration as \emph{restore stall}. The increases in both TTFT and TPOT indicate that restore stall affects both the time to begin generating a response and subsequent token generation.

\begin{figure}[t]
\centering
\subfloat[DMA-based restoration: vLLM\label{fig:rca-loop-dma}]{%
  \includegraphics[width=.9\linewidth]{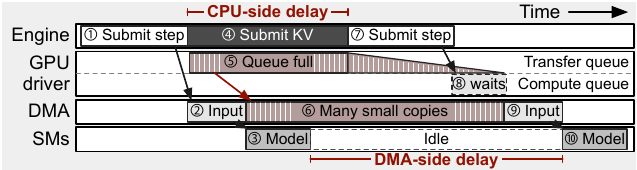}}\\
\vspace{-1em}
\subfloat[SM-based restoration: Strata\label{fig:rca-loop-sm}]{%
  \includegraphics[width=.9\linewidth]{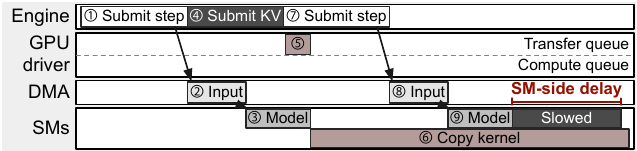}}
\caption{Root causes of KV restore stall in two approaches.}
\label{fig:rca-loop}\vspace{-1.5em}
\end{figure}

\section{Root-Cause Analysis}\label{sec:analysis}

\subsection{Root Cause of DMA-Based Restore Stalls}\label{sec:4.1}
\noindent\textbf{CPU-side delay.}
{Fig.~\ref{fig:rca-loop}a illustrates vLLM's execution. The engine submits the current step's input copy and model computation requests ($\circled{1}$), whose corresponding operations run in order on the DMA engine ($\circled{2}$) and SMs ($\circled{3}$). It then submits one copy request per page to the transfer queue for KV restoration ($\circled{4}$), before scheduling the next step (\S\ref{sec:background}). With asynchronous scheduling, the engine aims to complete this submission and schedule the next step before the current model computation ends.}

{However, a large KV restoration fills the transfer queue before all copy requests have been submitted ($\circled{5}$). Queue space becomes available only as the DMA engine performs the queued copies ($\circled{6}$), forcing the engine to wait before submitting the remaining requests. This delays submission of the next step ($\circled{7}$) until after the current model computation has completed. We call the time spent submitting all copy requests for a KV restoration the \emph{CPU-side delay}.}

{Fig.~\ref{fig:rca-host} quantitatively shows how CPU-side delay grows with the number of copy requests. We empirically find that the transfer queue holds about 29K copy requests on an H100 GPU; its capacity is set by the vendor and is not configurable. When the requests fit in the queue (29K in x-axis), submission completes within 9 ms. Beyond this capacity, the delay increases to 110 ms and grows further with more copy requests.} 

{Especially, long-context KV restoration can easily exceed this limit: the 90th-percentile (P90) restoration in the workload of \S\ref{sec:motivation} restores 1.8K blocks of a 28-layer model, requiring $\sim$50K copy requests. Because queue capacity is measured in requests rather than bytes, whether submission blocks depends on the number of copy requests, not the actual amount of data.}

\noindent\textbf{DMA-side delay.}
{Even after the engine submits the step ($\circled{7}$), the input copy of the next step ($\circled{9}$) can remain blocked by KV restoration still running on the DMA engine ($\circled{6}$). The input copy and restoration copies use separate queues but share the same DMA engine (\S\ref{sec:background}). The DMA engine processes the previously submitted restoration copies first~\cite{nvidia-open-gpu, nvidia-ga100-manual}, so the input copy waits until the last restoration copy completes ($\circled{8}$). The DMA engine then performs the input copy ($\circled{9}$), after which the SMs start the next model computation ($\circled{10}$). Until then, the SMs remain idle after the current model computation ends. We call the input copy's waiting time for the DMA engine the \emph{DMA-side delay}.}

{Fig.~\ref{fig:rca-device} shows how DMA-side delay increases with the number of copy operations. It shows that the delay reaches $\sim$150 ms. Especially, the delay grows linearly because each operation transfers a fixed-size page, and the input copy must wait until all pending restoration copies complete.}

\newlength{\rateSubcapPull} \setlength{\rateSubcapPull}{2pt}
\newlength{\rateCapPull}    \setlength{\rateCapPull}{3pt}
\newlength{\rcaTopPull}     \setlength{\rcaTopPull}{0pt}

\newcommand{\ratepull}[1]{%
  \raisebox{-\rateSubcapPull}[\dimexpr\height-\rateSubcapPull\relax][0pt]{#1}}

\subsection{Root Cause of SM-Based Restoration}\label{sec:4.2}
\noindent\textbf{SM-side delay.}
{Fig.~\ref{fig:rca-loop}b shows Strata's execution. The current step runs similarly to vLLM ($\circled{1}$--$\circled{3}$), but KV restoration uses a copy kernel that copies the pages from CPU memory to their GPU destinations~\cite{Strata}. The engine thus submits a single kernel launch request ($\circled{4}$) instead of a separate copy request per page as in the DMA-based approach. This request occupies only one entry in the GPU driver's queue ($\circled{5}$), and the kernel runs on the SMs ($\circled{6}$). Submission therefore completes promptly, which allows the engine to submit the next step ($\circled{7}$) without the long CPU-side delay. As restoration does not use the DMA engine, the next step's input copy proceeds without waiting for restoration ($\circled{8}$), also avoiding the DMA-side delay.}

\begin{figure}[t]
\centering
\hspace*{10pt}%
\subfloat[CPU-side delay\label{fig:rca-host}]{\hspace*{-10pt}\includegraphics[width=0.32\linewidth]{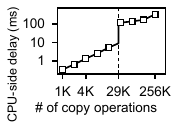}\hspace*{10pt}}\hfill
\subfloat[DMA-side delay\label{fig:rca-device}]{\hspace*{-10pt}\includegraphics[width=0.32\linewidth]{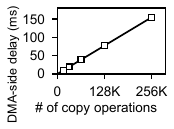}\hspace*{10pt}}\hfill
\subfloat[SM-side delay\label{fig:rca-forward}]{\hspace*{-10pt}\includegraphics[width=0.32\linewidth]{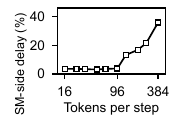}\hspace*{10pt}}%
\hspace*{-10pt}
\caption{Quantitative analysis of three root causes.}
\label{fig:rca-delays}\vspace{-1.5em}
\end{figure}

{However, the next step's model computation now runs alongside the copy kernel on the SMs ($\circled{9}$). Strata limits the copy kernel to a small subset of SMs to reduce interference, but this does not eliminate contention entirely. Even when the kernels run on different SMs, they share the L2 cache and GPU memory bandwidth, which can introduce additional contention.
Also, as the number of tokens per step---the total across all requests in the batch---increases, model computation occupies more SMs \cite{nvidia-gemm-guide}. Thus, even a copy kernel using only a few SMs can slow inference of the batch. We call this increase in model computation time the \emph{SM-side delay}.}

{Fig.~\ref{fig:rca-forward} shows how Strata's SM-side delay grows with the number of tokens per step. We measure the relative increase in GEMM kernel execution time when running alongside the copy kernel compared with running alone, since GEMM kernels account for most of the model computation time~\cite{wang2025llmchar, nanoflow}. With 96 or fewer tokens per step, the delay stays within 4\%, as the GEMM kernels leave some SMs idle. Beyond 96 tokens, they occupy all SMs, and the delay rises to 13\% at 128 tokens and 36\% at 384 tokens.}

\subsection{Summary}
{Our analysis shows that all three resources (i.e., CPU, DMA engine, and SMs) involved in KV restoration can delay step submission, input copying, and model computation, respectively. We therefore fundamentally redesign the KV restoration path to use all three resources efficiently while minimizing the delays.}

\section{\perry Design}\label{sec:design}
{\perry addresses the three root causes of KV restore stalls as follows.
First, DMA-side delay occurs as input copies wait behind bulk KV transfers on the same DMA engine. \perry separates them by assigning the relatively small input copies to the SMs while leaving bulk KV transfers on the DMA engine. We realize this separation through \emph{DMA-bypass kernel}, allowing each step to get its inputs without waiting for KV restoration.}

{Second, CPU-side delay occurs because page-level copy requests fill the transfer queue, forcing the serving engine to wait before submitting the remaining requests. \perry introduces the \emph{stage-then-scatter} mechanism, which first transfers whole blocks into contiguous GPU memory, then uses the SMs to place their pages at the final, non-contiguous destinations. It requires one DMA copy request per block instead of one per page, reducing the time the CPU spends submitting restoration work.} 

{Third, SM-side delay occurs when restoration competes with model computation on the SMs. \perry minimizes the work assigned to the SMs: the DMA-bypass kernel handles only small input copies, and the scatter kernel performs only GPU-local page placement after the DMA engine completes the CPU-to-GPU transfers.}

\begin{figure}[t]
\centering
\includegraphics[width=.95\linewidth]{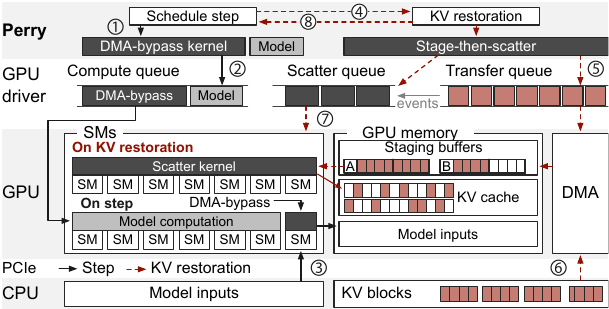}\vspace{-.5em}
\caption{\sys{Perry} architecture and workflow.}
\label{fig:design}\vspace{-1.5em}
\end{figure}

\subsection{Workflow}
{Fig.~\ref{fig:design} shows the workflow of \perry. For each step, \perry schedules a batch of ready requests and submits DMA-bypass kernel launch followed by the model computation request ($\circled{1}$). The GPU driver places them in the compute queue in this order ($\circled{2}$). The SMs execute the DMA-bypass kernel to copy the model inputs from CPU memory to GPU memory ($\circled{3}$), then begin model computation.}

{For a waiting request, \perry initiates stage-then-scatter ($\circled{4}$). Specifically, it submits 1) block copy requests to the transfer queue and 2) scatter kernel launch requests to a separate scatter queue ($\circled{5}$). The DMA engine transfers the blocks into a contiguous \emph{staging buffer} pre-allocated by \perry ($\circled{6}$). After the corresponding transfers complete, the SMs execute the \emph{scatter kernel} to move the pages in the staging buffer to their final KV-cache locations ($\circled{7}$).}

{\perry then schedules the next step without waiting for the current model computation or KV restoration to complete. Once all restored pages have been scattered, the engine is notified, and the waiting request becomes ready to join a later batch ($\circled{8}$).}

\subsection{DMA-bypass Kernel}\label{sec:5.1}
{\perry uses the DMA-bypass kernel to perform small input copies on the SMs, allowing them to proceed without waiting behind KV transfers on the DMA engine. This design should preserve input correctness while keeping SM use small.}

\noindent\textbf{Preserving input copy correctness.}
{Execution of the DMA-bypass kernel requires careful coordination. For instance, model computation could read incomplete inputs if it started before the copy finished, and the copy could read incorrect inputs if the engine overwrote the CPU source memory too early. \perry therefore preserves two correctness properties: 1) ordering to ensure that the model inputs reach GPU memory before model computation starts, and 2) consistency to ensure that the inputs remain unchanged in CPU memory until the DMA-bypass kernel finishes copying them.}

{To preserve ordering, \perry submits the DMA-bypass kernel before model computation in the same compute queue. The kernels execute in order, so model computation starts only after its inputs have been copied to GPU memory.}

{Consistency requires additional care under asynchronous scheduling (\S\ref{sec:background}), where the engine may prepare the next step before the DMA-bypass kernel executes. If the engine reuses the same CPU memory region to store the next step's inputs, the kernel may copy the wrong data. To prevent this, \perry records an event immediately after the DMA-bypass kernel in the compute queue. The event signals that the preceding kernel has completed, and the engine permits reuse of the CPU memory only after this signal.}

\noindent\textbf{Keeping the SMs lightweight.}
{Moving copies to the SMs should not introduce substantial SM-side delay. \perry therefore restricts the bypass to only small copies and leaves bulk KV transfers on the DMA engine. {For each input copy, \perry launches the DMA-bypass kernel on one SM.} Our measurements show that a single SM is sufficient and that more SMs do not improve copy time (Fig. \ref{fig:param-byp}). {Note that the DMA-bypass kernel causes no SM-side delay. A compute queue starts each kernel only after the preceding one completes, and \perry submits the DMA-bypass kernel to the same queue as model computation. The two thus never run concurrently and do not contend for the SMs.}}

\begin{figure}[t]
\begin{lstlisting}[
    style=xkernel,
    basicstyle=\fontsize{7pt}{8pt}\selectfont\ttfamily,
    numbers=left,
    firstnumber=1,
    stepnumber=1,
    numberstyle=\tiny\color{gray},
    numbersep=8pt,
    xleftmargin=1.8em
]
@triton.jit
def bypass_kernel(src, dst, n, PIECE):
    for i in range(tl.cdiv(n, PIECE)):
        offs = i * PIECE + tl.arange(0, PIECE)
        mask = offs < n
        data = tl.load(src + offs, mask=mask)
        tl.store(dst + offs, data, mask=mask)
\end{lstlisting}
\caption{DMA-bypass kernel implementation.}
\label{fig:bypass-kernel}\vspace{-1.5em}
\end{figure}

\noindent\textbf{Implementation.}
{We implement the kernel as shown in Fig.~\ref{fig:bypass-kernel}. It reads GPU-accessible, page-locked CPU memory directly over PCIe using unified virtual addressing (UVA)~\cite{cuda-guide, nvidia-overlap-transfers}, bypassing the DMA engine (line~6). \perry provides the CPU source address, GPU destination address, and input size (line~2). The kernel then copies the inputs to the destinations expected by model computation, so the model kernels need no change. To handle input sizes that vary across steps, it loops over fixed-size pieces (lines~3--4), loading each piece from CPU memory and storing it in GPU memory (lines~6--7). For the final piece, it masks accesses beyond the input size to prevent out-of-bounds reads and writes (line~5).}

\subsection{Stage-then-Scatter}\label{sec:5.2}
{Stage-then-scatter separates restoration into two phases: the DMA engine first stages blocks in the contiguous staging buffer, and the SMs then scatter their pages to the final GPU memory locations. This reduces the number of CPU-side submissions.}

\noindent\textbf{Trading an extra copy for fewer submissions.}
{Existing DMA-based KV restoration requires one copy request per page because the GPU destinations are non-contiguous. \perry instead pre-allocates a contiguous staging buffer. Since the $L$ pages of each block are already contiguous in CPU memory, one DMA copy transfers the entire block into this buffer. This reduces the $L$ copy requests per block to a single request. The scatter kernel then moves the pages to their final destinations.}

{This adds a GPU-local copy from the staging buffer to the final destinations. However, the DMA engine transfers the same amount of data: the KV cache still crosses PCIe only once, through fewer, larger copies. The additional copy uses GPU memory bandwidth, which is much higher than CPU-to-GPU bandwidth. For example, the H100 GPU has a peak memory bandwidth of 3 TB/s \cite{nvidia-hopper}, compared with the CPU-to-GPU bandwidth of 55.4 GB/s measured in our environment. \perry aims to exploit this high GPU memory bandwidth by copying pages in parallel, shortening the time scattering uses SM resources.}

\noindent\textbf{Keeping scattering short.}
{Restricting scattering to a few SMs can leave internal GPU memory bandwidth underutilized and prolong the copy. This can delay both staging and model computation: if scattering falls behind staging, the DMA engine must wait for buffer space, while prolonged scattering can contend with model computation for longer. \perry therefore distributes independent page copies across all SMs to exploit GPU memory bandwidth and finish scattering quickly. We validate this choice in evaluation (Fig.~\ref{fig:param-scat})---using all SMs achieves the highest restoration throughput and yields the lowest SM-side delay among different SM allocations.}

{\noindent\textbf{Avoiding blocking between staging and scattering.}
Using a single buffer makes staging and scattering block each other.
For example, once the DMA engine fills the buffer, the SMs start scattering its pages, and new blocks cannot be staged into it until scattering finishes; otherwise, they would overwrite pages not yet scattered. The DMA engine thus sits idle during each scattering operation.
Enlarging the buffer makes such stalls less frequent but consumes precious GPU memory that could otherwise store model parameters and KV caches.}

{\perry therefore allocates two independent staging buffers and alternates their roles between staging and scattering. Each buffer holds $H$ blocks. The DMA engine first fills buffer A; while the SMs scatter A, it fills B; while they scatter B, it fills A again, and so on. This allows staging and scattering to overlap.}

We also synchronize the role transitions of the two buffers. Scattering should start only after the corresponding DMA transfers complete, and a buffer is refilled only after its scattering finishes. Otherwise, the scatter kernel could read incomplete or overwritten pages. To synchronize the two, \perry uses CUDA's built-in event mechanism \cite{cuda-event}: each queue records an event after its work on a buffer, and the other queue waits for that event before accessing the buffer (``events'' in Fig. \ref{fig:design}). These event operations are asynchronous, which allows \perry to proceed without waiting while the GPU synchronizes the two queues.

\noindent\textbf{Implementation.}
{Fig.~\ref{fig:scatter-kernel} shows the scatter kernel. Staging preserves block and layer order, so the kernel computes each page's source address from its page number and size (line~5). For the non-contiguous destinations, \perry supplies a \emph{page address table} containing the final locations managed by the serving engine (line~6). It uploads this small table using the DMA-bypass kernel before the first scatter kernel begins.}

{The kernel distributes pages among the \texttt{M} SMs it runs on: SM \texttt{k} copies pages \texttt{k}, \texttt{k+M}, \texttt{k+2M}, and so on (lines~3--4). Each page belongs to exactly one SM, allowing the SMs to work independently. Each SM copies its assigned pages in fixed-size pieces from the staging buffer to the destinations specified by the table (lines~7--10).}

\begin{figure}[t]
\begin{lstlisting}[
    style=xkernel,
    basicstyle=\fontsize{7pt}{8pt}\selectfont\ttfamily,
    numbers=left,
    firstnumber=1,
    stepnumber=1,
    numberstyle=\tiny\color{gray},
    numbersep=8pt,
    xleftmargin=1.8em,
    linebackgroundcolor={%
        \ifnum\value{lstnumber}>4\relax
            \ifnum\value{lstnumber}<7\relax
                \color{xkHighlight}%
            \fi
        \fi
    }
]
@triton.jit
def scatter_kernel(buf, table, N, S, M, PIECE):
    k = tl.program_id(0)
    for j in range(k, N, M):
        src = buf + j * S
        dst = tl.load(table + j)
        for i in range(S // PIECE):
            offs = i * PIECE + tl.arange(0, PIECE)
            data = tl.load(src + offs)
            tl.store(dst + offs, data)
\end{lstlisting}
\caption{Scatter kernel implementation.}
\label{fig:scatter-kernel}\vspace{-1.5em}
\end{figure}

\section{Evaluation}\label{sec:eval}

We implement \perry on top of vLLM in approximately 1K lines of Python, including new GPU kernels (DMA-bypass and scatter kernels) by Triton \cite{triton}.
We evaluate two models, Qwen2.5 (7B) and Phi-3 (14B)~\cite{phi3}. For each model, the request rates range from a light load to a load beyond what vLLM can sustain. For Qwen2.5, we use the same setup as in \S\ref{sec:mot-setup}, but vary the rate from 10 to 50\,req/s in increments of 10\,req/s. For Phi-3, we also use the same setup, except that we use two H100 GPUs with a tensor parallelism of 2, enable KV offloading to 340\,GB of CPU memory, and vary the rate from 8 to 24\,req/s.

We evaluate the following four items:
\begin{itemize}[leftmargin=*,itemsep=0pt,topsep=0pt]
    \item \textbf{Serving latency}: mean and P99 of TTFT, TPOT, and E2E latency (\S\ref{sec:eval-e2e}).
    \item \textbf{KV restoration throughput}: amount of restored KV cache divided by time spent on the restoration (\S\ref{sec:eval-restore}).
    \item \textbf{Microbenchmarks}: CPU-side, DMA-side, and SM-side delays causing restore stalls (\S\ref{sec:eval-abl}).
    \item \textbf{Parameter analysis}: delay analysis by varying \perry's parameters (allocated SMs for the DMA-bypass and scatter kernels and staging buffer sizes (\S\ref{sec:eval-param})).
\end{itemize}

\newlength{\rateLegendGap}  \setlength{\rateLegendGap}{-12pt} %

\newsavebox{\ratebox}
\newcommand{\ratepanel}[2]{%
  \ratepull{%
    \sbox{\ratebox}{\includegraphics[width=0.139\textwidth]{#2}}%
    \makebox[0.139\textwidth][l]{\hspace*{-9pt}\usebox{\ratebox}%
      \hspace*{-\wd\ratebox}%
      \rlap{\hspace*{0.35\wd\ratebox}%
        \raisebox{0.86\ht\ratebox}{\scriptsize\textsf{#1}}}}}}%

\newcommand{\restorepanel}[1]{%
  \ratepull{\makebox[0.139\textwidth][l]{\hspace*{-9pt}%
    \includegraphics[width=0.139\textwidth]{#1}}}}

\newcommand{\ratelegend}{%
  \includegraphics[width=0.43\textwidth]{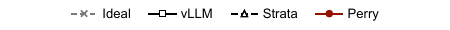}\\[\rateLegendGap]}

\newcommand{\ratecapgap}{\par\vspace*{-\rateCapPull}}

\begin{figure*}[t]
\centering
\ratelegend
\hspace*{11pt}%
\subfloat[TTFT\label{fig:rate-ttft}]{%
  \ratepanel{Mean}{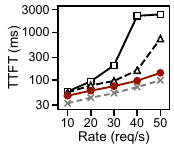}%
  \ratepanel{P99}{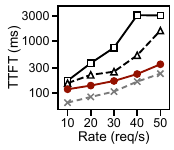}}\hfill
\subfloat[TPOT\label{fig:rate-tpot}]{%
  \ratepanel{Mean}{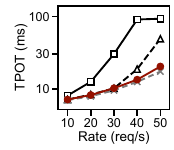}%
  \ratepanel{P99}{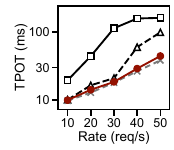}}\hfill
\subfloat[E2E latency\label{fig:rate-e2e}]{%
  \ratepanel{Mean}{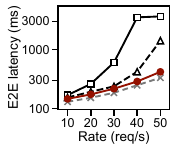}%
  \ratepanel{P99}{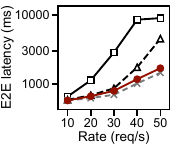}}\hfill
\subfloat[Restoration\label{fig:rate-restore}]{%
  \restorepanel{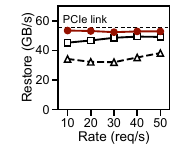}}
\ratecapgap
\caption{Serving latency (mean and P99, $\downarrow$: better) and KV restoration throughput ($\uparrow$: better): Qwen2.5 (7B) on an H100 GPU.}
\label{fig:rate}\vspace{-1em}
\end{figure*}

\begin{figure*}[t]
\centering
\ratelegend
\hspace*{11pt}%
\subfloat[TTFT\label{fig:tp-ttft}]{%
  \ratepanel{Mean}{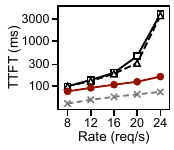}%
  \ratepanel{P99}{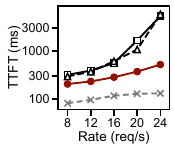}}\hfill
\subfloat[TPOT\label{fig:tp-tpot}]{%
  \ratepanel{Mean}{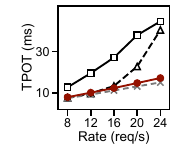}%
  \ratepanel{P99}{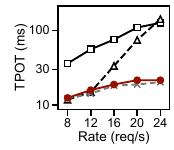}}\hfill
\subfloat[E2E latency\label{fig:tp-e2e}]{%
  \ratepanel{Mean}{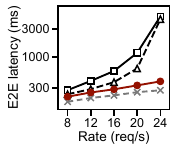}%
  \ratepanel{P99}{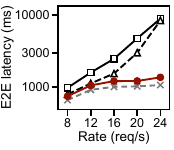}}\hfill
\subfloat[Restoration\label{fig:tp-restore}]{%
  \restorepanel{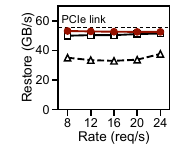}}
\ratecapgap
\caption{Serving latency (mean and P99, $\downarrow$: better) and KV restoration throughput ($\uparrow$: better): Phi-3 (14B) on two H100 GPUs.}
\label{fig:tp}\vspace{-1.7em}
\end{figure*}

\subsection{Serving Latency}\label{sec:eval-e2e}
\textbf{TTFT.}
Fig.~\ref{fig:rate-ttft} shows the mean and P99 TTFT for Qwen2.5. Compared to vLLM, \perry reduces mean by 18\% (10\,req/s)--96\% (40\,req/s) and P99 by 31\% (10\,req/s)--92\% (40\,req/s). Compared to Strata, \perry reduces mean by 15\% (10\,req/s)--81\% (50\,req/s) and P99 by 24\% (10\,req/s)--77\% (50\,req/s).

On average across request rates, the mean TTFT of vLLM and Strata is 12.5$\times$ and 3$\times$ that of the ideal case (P99: 9.1$\times$ and 3.5$\times$). In contrast, \perry exceeds the ideal case by only 14--43\,ms in mean and 53--120\,ms in P99, a gap 38$\times$ and 19$\times$ smaller than vLLM's, and 6.8$\times$ and 5.8$\times$ smaller than Strata's.

Fig.~\ref{fig:tp-ttft} shows the mean and P99 TTFT for Phi-3 on two GPUs. Compared to vLLM, \perry reduces mean by 22\% (8\,req/s)--96\% (24\,req/s). Compared to Strata, it reduces mean by 23\% (8\,req/s)--95\% (24\,req/s). Its mean TTFT exceeds that of the ideal case by only 35--88\,ms.

\textbf{TPOT.}
Fig.~\ref{fig:rate-tpot} shows the mean and P99 TPOT for Qwen2.5. Compared to vLLM, \perry reduces mean by 12\% (10\,req/s)--85\% (40\,req/s) and P99 by 49\% (10\,req/s)--84\% (30\,req/s). Compared to Strata, \perry is within 1\% up to 30\,req/s and 29\% (40\,req/s)--59\% (50\,req/s) lower in mean beyond it, and reduces P99 by 1\% (10\,req/s)--56\% (50\,req/s).
Also, \perry is close to the ideal case: its mean TPOT is within 1.07$\times$ of the ideal case up to 40\,req/s and 1.2$\times$ at 50\,req/s.

Fig.~\ref{fig:tp-tpot} shows the mean and P99 TPOT for Phi-3 on two GPUs. Compared to vLLM, \perry reduces mean by 23\% (8\,req/s)--78\% (24\,req/s). Compared to Strata, its mean TPOT is within 2\% up to 12\,req/s and 5\% (16\,req/s)--72\% (24\,req/s) lower beyond it. Also, its mean TPOT is within 1.1$\times$ of the ideal case. %

\begin{figure*}[t]\vspace{-1em}
\centering
\vspace*{-\rcaTopPull}\vspace*{7pt}%
\begin{minipage}[t]{0.448\textwidth}
\centering
\abllegend\hspace*{10pt}%
\subfloat[CPU-side delay\label{fig:abl-host}]{\ablpanel{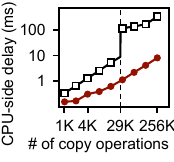}}\hfill
\subfloat[DMA-side delay\label{fig:abl-device}]{\ablpanel{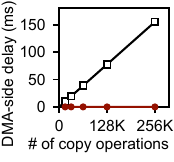}}\hfill
\subfloat[SM-side delay\label{fig:abl-forward}]{\ablpanel{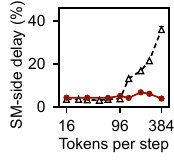}}%
\hspace*{-10pt}
\ratecapgap
\caption{Microbenchmarks ($\downarrow$: better).}
\label{fig:abl-delays}
\end{minipage}\hfill
\begin{minipage}[t]{0.522\textwidth}
\centering
\captionsetup[subfloat]{justification=centering}
\subfloat[Allocated SMs\\ for DMA-bypass kernel\label{fig:param-byp}]{\parampanel{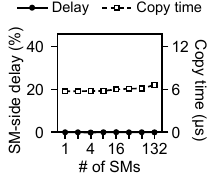}}\hfill
\subfloat[Allocated SMs\\ for scatter kernel\label{fig:param-scat}]{\parampanel{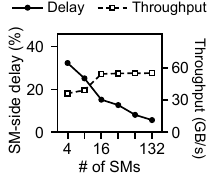}}\hfill
\subfloat[Staging buffer size\label{fig:param-stg}]{\parampanel{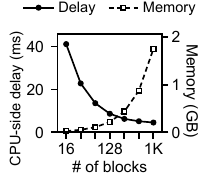}}
\ratecapgap
\caption{Parameter analysis of \perry.}
\label{fig:param}
\end{minipage}
\vspace{-1.4em}
\end{figure*}

\textbf{E2E latency.}
Fig.~\ref{fig:rate-e2e} shows the mean and P99 E2E latency for Qwen2.5. Compared to vLLM, \perry reduces mean by 14\% (10\,req/s)--92\% (40\,req/s) and P99 by 12\% (10\,req/s)--86\% (40\,req/s). Compared to Strata, it reduces mean by 5\% (10\,req/s)--70\% (50\,req/s) and P99 by 2\% (10\,req/s)--63\% (50\,req/s). \perry also stays close to the ideal case: its mean E2E latency is 1.12$\times$ (10\,req/s)--1.26$\times$ (50\,req/s) that of the ideal case, whereas Strata and vLLM reach 4.3$\times$ (50\,req/s) and 14.2$\times$ (40\,req/s), respectively.

Fig.~\ref{fig:tp-e2e} shows the mean and P99 E2E latency for Phi-3 on two GPUs. Compared to vLLM, \perry reduces mean by 22\% (8\,req/s)--92\% (24\,req/s). Compared to Strata, it reduces mean by 9\% (8\,req/s)--91\% (24\,req/s). At 24\,req/s, vLLM and Strata cannot keep up with the arrivals, reaching 17.7$\times$ and 15.9$\times$ the mean E2E latency of the ideal case, whereas \perry remains at 1.4$\times$. These results demonstrate \perry's effectiveness for different models and multiple GPUs.

These results also show that \perry's improvement grows with the request rate, because the delays in vLLM and Strata become more severe as the rate increases.

\subsection{KV Restoration Throughput}\label{sec:eval-restore}
Fig.~\ref{fig:rate-restore} shows the KV restoration throughput for Qwen2.5. On average across request rates, \perry achieves 52.9\,GB/s (95\% of the 55.4-GB/s PCIe bandwidth), utilizing the PCIe bandwidth 1.11$\times$ and 1.54$\times$ better than vLLM and Strata, respectively. The gap to vLLM is small because vLLM also restores through the DMA engine: its restore stall comes not from a slow transfer but from the transfer delaying step submission and input copies (\S\ref{sec:4.1}). \perry thus achieves both high throughput and low latency.

Fig.~\ref{fig:tp-restore} shows the KV restoration throughput for Phi-3 on two GPUs. On average across request rates, \perry achieves 52.7\,GB/s (95\% of the PCIe bandwidth), utilizing the PCIe bandwidth 1.04$\times$ and 1.54$\times$ better than vLLM and Strata, respectively. 

\subsection{Microbenchmarks}\label{sec:eval-abl}

We compare \perry with the technique that suffers from each delay (\S\ref{sec:analysis}): vLLM for the CPU-side and DMA-side delays, which arise only in DMA-based restoration, and Strata for the SM-side delay, which arises only in SM-based restoration.

\textbf{CPU-side delay.} %
Fig.~\ref{fig:abl-host} shows the CPU-side delay. Compared to vLLM, \perry reduces the delay by 100$\times$ when vLLM's copy operations first exceed the transfer queue capacity, and by 40$\times$ at 256K copy operations. This reduction comes from submitting at most one copy operation per block instead of one per page.

\textbf{DMA-side delay.}
Fig.~\ref{fig:abl-device} shows the DMA-side delay of an input copy that becomes ready when a restoration starts. In vLLM, the input copy waits until the restoration completes, up to 155\,ms at 256K copy operations, whereas \perry keeps the delay below 0.03\,ms regardless of the restoration size, a reduction of up to 8,400$\times$. \perry avoids this waiting by performing input copies by DMA-bypass kernel.

\textbf{SM-side delay.}
Fig.~\ref{fig:abl-forward} shows the SM-side delay. \perry's maximum delay is 5.3$\times$ lower than Strata's. Its delay is lower at 128 or more tokens per step, when model computation occupies all SMs, but is at most 1.3\% higher at 16--96 tokens per step. \perry limits interference by confining scattering to GPU-local copies that complete quickly.

\subsection{Parameter Analysis}\label{sec:eval-param}
\textbf{Allocated SMs for DMA-bypass kernel.}
Fig.~\ref{fig:param-byp} shows the SM-side delay and the copy time of 2 KB input copy, the average size in our workload, as the number of SMs for the kernel increases. Using more SMs does not make the input copy faster: it takes 5.8\,$\mu$s with one SM and 5.8--6.6\,$\mu$s with 2 to 132 SMs. An input copy is so small that the fixed cost of launching the kernel dominates its copy time, leaving nothing to parallelize. The SM-side delay stays at zero regardless of the number of SMs. So, we use one SM.

\textbf{Allocated SMs for scatter kernel.}
Fig.~\ref{fig:param-scat} shows the SM-side delay and the KV restoration throughput over the number of SMs. With fewer than 16 SMs, scattering is slower than staging and limits the restoration throughput (36.3\,GB/s with 4 SMs). With 16 or more, the throughput saturates at the PCIe bandwidth (54.4\,GB/s), but the SM-side delay keeps decreasing, from 15.2\% with 16 SMs to 5.7\% with all 132 SMs. Unlike in Strata, using more SMs reduces the SM-side delay, as GPU-local scattering completes sooner and overlaps with model computation for a shorter time. We thus use all SMs.

\textbf{Staging buffer size.}
Fig.~\ref{fig:param-stg} shows the CPU-side delay and the memory of the staging buffer over the number of blocks per buffer. The CPU-side delay drops sharply from 41.1\,ms at 16 blocks to 8.7\,ms at 128 blocks. Beyond that, 8$\times$ more blocks reduce it by only 4.1\,ms while taking 8$\times$ more memory (1.8\,GB). We thus use 128 blocks per buffer (224\,MB in total).

\section{Related Work}\label{sec:related}
KV restoration techniques are categorized into DMA-based~\cite{vllm-offloading, CachedAttention, Mooncake, LMCache, mma} and SM-based~\cite{Strata, directkv} approaches (\S\ref{sec:background}). We analyze vLLM and Strata as representatives of these two approaches. Others within each category follow the same restoration path through the CPU, DMA engine, and SMs. Thus, we believe that the identified bottlenecks also arise in these techniques and that our analysis and the benefits of addressing them extend to these techniques.

\section{Discussion}\label{sec:discussion}
One might suggest a GPU memory layout that keeps each block contiguous, so that its pages are not scattered across GPU memory. However, such a layout is impractical for serving. Model computation proceeds layer by layer, and most of its kernels expect the KV cache of each layer in one contiguous region~\cite{vllm-src}. A block-contiguous layout is thus unsupported by common attention kernels and available only as an option for specialized models~\cite{vllm-offloading}. It also complicates layer-wise loading, a technique that loads the KV cache of a layer while the preceding layers are computed~\cite{sglang-hicache}. So the layout that splits a block into $L$ non-contiguous pages is the de facto standard of recent serving systems \cite{vllm-kv-layout, sglang-hicache}, and \perry is built on it.

\section{Conclusion}\label{sec:conclusion}
To our knowledge, this work is the first to reveal why overlapping KV restoration with inference can still delay LLM serving: copy submission, DMA scheduling, and SM contention each obstruct inference progress. \perry addresses the bottlenecks through its DMA-bypass kernel and stage-then-scatter, keeping small input copies off the DMA engine and confining SM work for restoration to GPU-local scattering. Our evaluation shows that \perry significantly accelerates LLM serving: it improves mean TTFT by 15\%--96\%, mean TPOT by up to 85\%, mean E2E latency by 5\%--92\%, and KV restoration throughput by 1.04$\times$--1.54$\times$ compared to vLLM and Strata.


\begin{thebibliography}{10}
\providecommand{\url}[1]{#1}
\csname url@samestyle\endcsname
\providecommand{\newblock}{\relax}
\providecommand{\bibinfo}[2]{#2}
\providecommand{\BIBentrySTDinterwordspacing}{\spaceskip=0pt\relax}
\providecommand{\BIBentryALTinterwordstretchfactor}{4}
\providecommand{\BIBentryALTinterwordspacing}{\spaceskip=\fontdimen2\font plus
\BIBentryALTinterwordstretchfactor\fontdimen3\font minus
  \fontdimen4\font\relax}
\providecommand{\BIBforeignlanguage}[2]{{%
\expandafter\ifx\csname l@#1\endcsname\relax
\typeout{** WARNING: IEEEtran.bst: No hyphenation pattern has been}%
\typeout{** loaded for the language `#1'. Using the pattern for}%
\typeout{** the default language instead.}%
\else
\language=\csname l@#1\endcsname
\fi
#2}}
\providecommand{\BIBdecl}{\relax}
\BIBdecl

\bibitem{vLLM}
W.~Kwon, Z.~Li, S.~Zhuang, Y.~Sheng, L.~Zheng, C.~H. Yu, J.~E. Gonzalez,
  H.~Zhang, and I.~Stoica, ``Efficient memory management for large language
  model serving with {PagedAttention},'' in \emph{Proceedings of the 29th
  Symposium on Operating Systems Principles (SOSP '23)}.\hskip 1em plus 0.5em
  minus 0.4em\relax Koblenz, Germany: Association for Computing Machinery, Oct.
  2023, pp. 611--626.

\bibitem{CachedAttention}
\BIBentryALTinterwordspacing
B.~Gao, Z.~He, P.~Sharma, Q.~Kang, D.~Jevdjic, J.~Deng, X.~Yang, Z.~Yu, and
  P.~Zuo, ``{Cost-Efficient} large language model serving for multi-turn
  conversations with {CachedAttention},'' in \emph{2024 USENIX Annual Technical
  Conference (USENIX ATC 24)}.\hskip 1em plus 0.5em minus 0.4em\relax Santa
  Clara, CA: USENIX Association, Jul. 2024, pp. 111--126. [Online]. Available:
  \url{https://www.usenix.org/conference/atc24/presentation/gao-bin-cost}
\BIBentrySTDinterwordspacing

\bibitem{Mooncake}
\BIBentryALTinterwordspacing
R.~Qin, Z.~Li, W.~He, J.~Cui, F.~Ren, M.~Zhang, Y.~Wu, W.~Zheng, and X.~Xu,
  ``Mooncake: Trading more storage for less computation {\textemdash} a
  {KVCache-centric} architecture for serving {LLM} chatbot,'' in \emph{23rd
  USENIX Conference on File and Storage Technologies (FAST 25)}.\hskip 1em plus
  0.5em minus 0.4em\relax Santa Clara, CA: USENIX Association, Feb. 2025, pp.
  155--170. [Online]. Available:
  \url{https://www.usenix.org/conference/fast25/presentation/qin}
\BIBentrySTDinterwordspacing

\bibitem{LMCache}
Y.~Liu, Y.~Cheng, J.~Yao, Y.~An, X.~Chen, S.~Feng, Y.~Huang, S.~Shen, R.~Zhang,
  K.~Du, and J.~Jiang, ``{LMCache}: An efficient {KV} cache layer for
  enterprise-scale {LLM} inference,'' arXiv preprint arXiv:2510.09665, 2025.

\bibitem{vllm-offloading}
\BIBentryALTinterwordspacing
O.~Ozeri and D.~Harnik, ``Inside {vLLM}'s new {KV} offloading connector:
  Smarter memory transfer for maximizing inference throughput,'' vLLM Blog,
  Jan. 2026. [Online]. Available:
  \url{https://vllm.ai/blog/2026-01-08-kv-offloading-connector}
\BIBentrySTDinterwordspacing

\bibitem{Strata}
\BIBentryALTinterwordspacing
Z.~Xie, Z.~Xu, M.~Zhao, Y.~An, V.~S. Mailthody, S.~Mahlke, M.~Garland, and
  C.~Kozyrakis, ``Strata: Hierarchical context caching for long context
  language model serving,'' in \emph{20th USENIX Symposium on Operating Systems
  Design and Implementation (OSDI 26)}.\hskip 1em plus 0.5em minus 0.4em\relax
  Seattle, WA: USENIX Association, Jul. 2026, pp. 1--16. [Online]. Available:
  \url{https://www.usenix.org/conference/osdi26/presentation/xie-zhiqiang}
\BIBentrySTDinterwordspacing

\bibitem{nvidia-dual-copy-engines}
\BIBentryALTinterwordspacing
{NVIDIA}, ``{NVIDIA Quadro} dual copy engines,'' NVIDIA Corporation, Tech. Rep.
  WP-05462-001\_v01, Oct. 2010. [Online]. Available:
  \url{https://www.nvidia.com/docs/IO/40049/Dual_copy_engines.pdf}
\BIBentrySTDinterwordspacing

\bibitem{nvidia-overlap-transfers}
\BIBentryALTinterwordspacing
M.~Harris, ``How to overlap data transfers in {CUDA C/C++},'' NVIDIA Technical
  Blog, Dec. 2012. [Online]. Available:
  \url{https://developer.nvidia.com/blog/how-overlap-data-transfers-cuda-cc/}
\BIBentrySTDinterwordspacing

\bibitem{Orion}
F.~Strati, X.~Ma, and A.~Klimovic, ``Orion: Interference-aware, fine-grained
  {GPU} sharing for {ML} applications,'' in \emph{Proceedings of the Nineteenth
  European Conference on Computer Systems (EuroSys '24)}.\hskip 1em plus 0.5em
  minus 0.4em\relax Athens, Greece: Association for Computing Machinery, Apr.
  2024, pp. 1075--1092.

\bibitem{Orca}
\BIBentryALTinterwordspacing
G.-I. Yu, J.~S. Jeong, G.-W. Kim, S.~Kim, and B.-G. Chun, ``Orca: A distributed
  serving system for {Transformer-Based} generative models,'' in \emph{16th
  USENIX Symposium on Operating Systems Design and Implementation (OSDI
  22)}.\hskip 1em plus 0.5em minus 0.4em\relax Carlsbad, CA: USENIX
  Association, Jul. 2022, pp. 521--538. [Online]. Available:
  \url{https://www.usenix.org/conference/osdi22/presentation/yu}
\BIBentrySTDinterwordspacing

\bibitem{cuda-guide}
{NVIDIA}, ``{CUDA C++} programming guide, release 12.9,''
  \url{https://docs.nvidia.com/cuda/archive/12.9.0/pdf/CUDA_C_Programming_Guide.pdf},
  2025.

\bibitem{yan2026driver}
Y.~Yan, I.~Karlin, and R.~Grant, ``Revealing {NVIDIA} closed-source driver
  command streams for {CPU--GPU} runtime behavior insight,'' in
  \emph{Proceedings of the 55th International Conference on Parallel Processing
  (ICPP '26)}.\hskip 1em plus 0.5em minus 0.4em\relax Singapore: Association
  for Computing Machinery, Sep. 2026, pp. 650--660.

\bibitem{vllm-async-sched}
{vLLM Project}, ``{SchedulerConfig}: async\_scheduling,''
  \url{https://docs.vllm.ai/en/v0.30.0/api/vllm/config/scheduler/}, 2026, vLLM
  v0.30.0 documentation.

\bibitem{sglang-v04}
{The SGLang Team}, ``{SGLang} v0.4: Zero-overhead batch scheduler, cache-aware
  load balancer, faster structured outputs,''
  \url{https://www.lmsys.org/blog/2024-12-04-sglang-v0-4}, Dec. 2024.

\bibitem{qwen25}
{Qwen Team}, A.~Yang, B.~Yang, B.~Zhang, B.~Hui, B.~Zheng, B.~Yu \emph{et~al.},
  ``{Qwen2.5} technical report,'' arXiv preprint arXiv:2412.15115, 2024.

\bibitem{LooGLE}
\BIBentryALTinterwordspacing
J.~Li, M.~Wang, Z.~Zheng, and M.~Zhang, ``{LooGLE}: Can long-context language
  models understand long contexts?'' in \emph{Proceedings of the 62nd Annual
  Meeting of the Association for Computational Linguistics (Volume 1: Long
  Papers)}.\hskip 1em plus 0.5em minus 0.4em\relax Bangkok, Thailand:
  Association for Computational Linguistics, Aug. 2024, pp. 16\,304--16\,333.
  [Online]. Available: \url{https://aclanthology.org/2024.acl-long.859/}
\BIBentrySTDinterwordspacing

\bibitem{sglang-hicache}
\BIBentryALTinterwordspacing
Z.~Xie, ``{SGLang HiCache}: Fast hierarchical {KV} caching with your favorite
  storage backends,'' LMSYS Org Blog, Sep. 2025. [Online]. Available:
  \url{https://www.lmsys.org/blog/2025-09-10-sglang-hicache}
\BIBentrySTDinterwordspacing

\bibitem{nvidia-hopper}
\BIBentryALTinterwordspacing
M.~Andersch, G.~Palmer, R.~Krashinsky, N.~Stam, V.~Mehta, G.~Brito, and
  S.~Ramaswamy, ``{NVIDIA Hopper} architecture in-depth,'' NVIDIA Technical
  Blog, Mar. 2022. [Online]. Available:
  \url{https://developer.nvidia.com/blog/nvidia-hopper-architecture-in-depth/}
\BIBentrySTDinterwordspacing

\bibitem{DistServe}
\BIBentryALTinterwordspacing
Y.~Zhong, S.~Liu, J.~Chen, J.~Hu, Y.~Zhu, X.~Liu, X.~Jin, and H.~Zhang,
  ``{DistServe}: Disaggregating prefill and decoding for goodput-optimized
  large language model serving,'' in \emph{18th USENIX Symposium on Operating
  Systems Design and Implementation (OSDI 24)}.\hskip 1em plus 0.5em minus
  0.4em\relax Santa Clara, CA: USENIX Association, Jul. 2024, pp. 193--210.
  [Online]. Available:
  \url{https://www.usenix.org/conference/osdi24/presentation/zhong-yinmin}
\BIBentrySTDinterwordspacing

\bibitem{Jenga}
C.~Zhang, K.~Du, S.~Liu, W.~Kwon, X.~Mo, Y.~Wang, X.~Liu, K.~You, Z.~Li,
  M.~Long, J.~Zhai, J.~Gonzalez, and I.~Stoica, ``{Jenga}: Effective memory
  management for serving {LLM} with heterogeneity,'' in \emph{Proceedings of
  the ACM SIGOPS 31st Symposium on Operating Systems Principles (SOSP
  '25)}.\hskip 1em plus 0.5em minus 0.4em\relax Seoul, Republic of Korea:
  Association for Computing Machinery, Oct. 2025, pp. 446--461.

\bibitem{nvidia-open-gpu}
\BIBentryALTinterwordspacing
{NVIDIA}, ``{NVIDIA} {Linux} open {GPU} kernel module source, version
  580.105.08,'' Nov. 2025, accessed: 2026-11-18. [Online]. Available:
  \url{https://github.com/NVIDIA/open-gpu-kernel-modules/tree/580.105.08}
\BIBentrySTDinterwordspacing

\bibitem{nvidia-ga100-manual}
\BIBentryALTinterwordspacing
------, ``{NVIDIA} open {GPU} documentation: {GA100} reference manuals,'' 2020,
  accessed: 2026-11-18. [Online]. Available:
  \url{https://github.com/NVIDIA/open-gpu-doc/tree/master/manuals/ampere/ga100}
\BIBentrySTDinterwordspacing

\bibitem{nvidia-gemm-guide}
------, ``Matrix multiplication background user's guide,''
  \url{https://docs.nvidia.com/deeplearning/performance/dl-performance-matrix-multiplication/index.html},
  2023, {NVIDIA} Deep Learning Performance Documentation.

\bibitem{wang2025llmchar}
H.~Wang, X.~Xiao, M.~Yan, Z.~Zhu, D.~Han, D.~Wang, W.~Li, X.~Ye, C.~Hu,
  H.~Chen, and G.~Sun, ``A systematic characterization of {LLM} inference on
  {GPUs},'' arXiv preprint arXiv:2512.01644, 2025.

\bibitem{nanoflow}
\BIBentryALTinterwordspacing
K.~Zhu, Y.~Gao, Y.~Zhao, L.~Zhao, G.~Zuo, Y.~Gu, D.~Xie, T.~Tang, Q.~Xu, Z.~Ye,
  K.~Kamahori, C.-Y. Lin, Z.~Wang, S.~Wang, A.~Krishnamurthy, and B.~Kasikci,
  ``{NanoFlow}: Towards optimal large language model serving throughput,'' in
  \emph{19th USENIX Symposium on Operating Systems Design and Implementation
  (OSDI 25)}.\hskip 1em plus 0.5em minus 0.4em\relax Boston, MA: USENIX
  Association, Jul. 2025, pp. 749--765. [Online]. Available:
  \url{https://www.usenix.org/conference/osdi25/presentation/zhu-kan}
\BIBentrySTDinterwordspacing

\bibitem{cuda-event}
{NVIDIA}, ``{CUDA} runtime {API}: Event management,''
  \url{https://docs.nvidia.com/cuda/archive/12.9.2/cuda-runtime-api/group__CUDART__EVENT.html},
  2025, accessed: 2026-11-19.

\bibitem{triton}
P.~Tillet, H.~T. Kung, and D.~Cox, ``Triton: An intermediate language and
  compiler for tiled neural network computations,'' in \emph{Proceedings of the
  3rd ACM SIGPLAN International Workshop on Machine Learning and Programming
  Languages (MAPL '19)}.\hskip 1em plus 0.5em minus 0.4em\relax Phoenix, AZ,
  USA: Association for Computing Machinery, Jun. 2019, pp. 10--19.

\bibitem{phi3}
M.~Abdin, J.~Aneja, H.~Awadalla \emph{et~al.}, ``{Phi-3} technical report: A
  highly capable language model locally on your phone,'' arXiv preprint
  arXiv:2404.14219, 2024.

\bibitem{mma}
L.~Tang, D.~Zhang, J.~Chen, P.~Huang, F.~Jin, C.~Xu, Y.~Chen, F.~Sun, and
  G.~Chen, ``{MultiPath} transfer engine: Breaking {GPU} and host-memory
  bandwidth bottlenecks in {LLM} services,'' \emph{arXiv preprint
  arXiv:2512.16056}, 2025.

\bibitem{directkv}
S.~Luo and H.~Shen, ``No buffer, no bottleneck: Efficient zero-copy {KV} cache
  offloading for long-context {LLMs},'' in \emph{20th USENIX Symposium on
  Operating Systems Design and Implementation (OSDI 26)}.\hskip 1em plus 0.5em
  minus 0.4em\relax Seattle, WA: USENIX Association, Jul. 2026, pp. 39--54.

\bibitem{vllm-src}
{vLLM Project}, ``{vLLM} v0.30.0 source code: Attention backends,''
  \url{https://github.com/vllm-project/vllm/tree/v0.30.0/vllm/v1/attention/backends},
  2026.

\bibitem{vllm-kv-layout}
\BIBentryALTinterwordspacing
L.~Wilkinson, ``{[RFC]}: Standardize {KV}-cache layouts,'' vLLM GitHub issue
  \#42082, May 2026. [Online]. Available:
  \url{https://github.com/vllm-project/vllm/issues/42082}
\BIBentrySTDinterwordspacing

\end{thebibliography}
\end{document}